\documentclass[9pt,twocolumn]{extarticle}

\usepackage[a4paper,left=16mm,right=16mm,top=18mm,bottom=22mm,columnsep=6mm]{geometry}
\usepackage[T1]{fontenc}
\usepackage{amsmath}
\usepackage{stix2}
\usepackage{graphicx}
\usepackage{xcolor}
\usepackage{anyfontsize}
\usepackage{hyperref}
\hypersetup{colorlinks,allcolors=blue,bookmarksopen=true}
\usepackage[numbers,super,sort&compress]{natbib}
\setcitestyle{open={[},close={]}}
\usepackage[font=small,labelfont=bf,labelsep=space,justification=justified,singlelinecheck=false]{caption}

\makeatletter
\renewcommand\section{\@startsection{section}{1}{\z@}{-18\p@ \@plus -4\p@ \@minus -2\p@}{6\p@}{\normalfont\fontsize{10}{12}\selectfont\bfseries}}
\renewcommand\subsection{\@startsection{subsection}{2}{\z@}{-14\p@ \@plus -3\p@ \@minus -2\p@}{5\p@}{\normalfont\fontsize{10}{12}\selectfont\bfseries}}
\renewcommand\subsubsection{\@startsection{subsubsection}{3}{\z@}{-12\p@ \@plus -2\p@ \@minus -2\p@}{4\p@}{\normalfont\fontsize{9}{11}\selectfont\bfseries}}
\newcommand\backsection{\@startsection{subsection}{2}{\z@}{-12\p@ \@plus -2\p@ \@minus -2\p@}{4\p@}{\normalfont\fontsize{10}{12}\selectfont\bfseries}}

\newcounter{tb@authors}
\newcounter{tb@addresses}
\def\tb@authorlist{}
\def\tb@addresslist{}
\def\tb@correstext{}
\def\tb@keywords{}
\def\tb@abstracthead{Abstract}
\def\tb@abstract{}
\renewcommand\author[2][]{\stepcounter{tb@authors}%
  \ifnum\value{tb@authors}>\@ne\g@addto@macro\tb@authorlist{\enspace|\enspace}\fi
  \g@addto@macro\tb@authorlist{#2\tb@affmark{#1}}}
\def\tb@affmark#1{\ifnum\value{tb@addresses}>\@ne\textsuperscript{#1}\fi}
\newcommand\address[2][]{\stepcounter{tb@addresses}\g@addto@macro\tb@addresslist{\par\noindent\textsuperscript{#1}#2}}
\newcommand\corres[1]{\gdef\tb@correstext{#1}}
\newcommand\keywords[1]{\gdef\tb@keywords{#1}}
\renewcommand\abstract[2][Abstract]{\gdef\tb@abstracthead{#1}\gdef\tb@abstract{#2}}
\renewcommand\maketitle{%
  \twocolumn[{%
    {\raggedright\fontsize{18}{21}\selectfont\bfseries\@title\par}\vskip 8\p@
    {\raggedright\fontsize{9.5}{12}\selectfont\tb@authorlist\par}\vskip 5\p@
    {\raggedright\fontsize{7.5}{10}\selectfont\tb@addresslist\par}\vskip 6\p@
    {\raggedright\fontsize{7.5}{10}\selectfont
     \ifx\tb@correstext\@empty\else\textbf{Correspondence:} \tb@correstext\par\vskip 3\p@\fi
     \ifx\tb@keywords\@empty\else\textbf{Keywords:} \tb@keywords\par\fi}\vskip 8\p@
    \noindent\colorbox{black!6}{\parbox{\dimexpr\textwidth-2\fboxsep\relax}{\vskip 5\p@
      {\fontsize{10}{13}\selectfont\bfseries\tb@abstracthead\par}\vskip 3\p@
      {\fontsize{9}{13}\selectfont\tb@abstract\par}\vskip 4\p@}}\par
    \vskip 14\p@}]%
  \thispagestyle{plain}}

\def\tb@oftotal{\ifdefined\PreviousTotalPages\ifnum\PreviousTotalPages>\z@\ of \PreviousTotalPages\fi\fi}
\def\ps@plain{\let\@oddhead\@empty\let\@evenhead\@empty
  \def\@oddfoot{\hfil\footnotesize\thepage\tb@oftotal\hfil}\let\@evenfoot\@oddfoot}
\makeatother

\begin{document}

\title{Projection-domain splatting for accelerating few-spoke radial MRI reconstruction}
\author[1]{Michael Ferraro}
\author[1]{Andrew Phair}
\author[1]{James Grover}
\author[1]{David E. J. Waddington}
\address[1]{Image X Institute, Sydney School of Health Sciences, Faculty of Medicine and Health, University of Sydney, Sydney, Australia}
\corres{M. Ferraro. e-mail: michael.ferraro@sydney.edu.au}

\abstract[ABSTRACT]{%
\textbf{Purpose:} Radial MRI reconstruction typically relies on the nonuniform fast Fourier transform (NUFFT), at a computational cost that effectively does not decrease with spoke count. This matters most for the few-spoke imaging enabled by compressed sensing and, increasingly, deep learning. We aimed to determine when projection-domain encoding, which instead scales in cost with spoke count, is more efficient than the NUFFT.
\par\smallskip
\textbf{Theory and Methods:} For an $N\times N$ image, NUFFT and Toeplitz normal operators incur an FFT cost of $\mathcal O(N^2\log N)$ per frame. Using the Fourier slice theorem, we instead splat coil-weighted pixels onto an oversampled one-dimensional grid per spoke and apply a one-dimensional FFT, costing $\mathcal O(SN^2)$ for $S$ spokes, which predicts an advantage at low spoke counts. We implemented KPSplat ($k$-space encoding by projection splatting) with forward, adjoint, and normal operators on GPUs and compared it with cuFINUFFT and Toeplitz operators in phantom, liver GRASP, and deep-learning (MoDL) breast reconstructions.
\par\smallskip
\textbf{Results:} Splatting matched an exact Fourier transform to within $10^{-6}$ and was more efficient than Toeplitz below 44--50 spokes per frame for $128^2$--$384^2$-pixel images on an RTX A6000. For one 13-spoke frame, KPSplat reached 32~dB PSNR in 0.37~s versus 0.72~s for Toeplitz. Increasing GRASP temporal resolution from 21 to 3 spokes per frame increased runtime 2.0-fold with splatting and 6.9-fold with cached Toeplitz. In eight-spoke MoDL, splatting reduced training update time from 1.18 to 0.39~s. 
\par\smallskip
\textbf{Conclusion:} For few-spoke radial MRI with uniformly sampled readouts, projection-domain splatting reduces repeated encoding cost without loss of accuracy.
}

\maketitle

\section{Introduction}\label{sec:introduction}

Radial sampling tolerates within-frame motion and high undersampling,\cite{glover1992pr,peters2000undersampled,winkelmann2007golden} and is used in many clinical applications, including free-breathing abdominal imaging, dynamic contrast-enhanced imaging, and real-time cardiac imaging.\cite{feng2014grasp,uecker2010realtime} With compressed sensing and, more recently, deep learning, the number of radial spokes needed to reconstruct each frame has fallen,\cite{block2007radialtv,feng2014grasp,terpstra2020mrigrt,elrewaidy2021mdcnn,catalan2025neuralfields} enabling finer temporal resolution and less motion within each frame. However, radial reconstruction is computationally expensive: the samples do not lie on a Cartesian grid, and operator cost is dominated by a fast Fourier transform (FFT) whose size is set by the image rather than the number of spokes. Real-time applications such as MRI-guided radiotherapy,\cite{ferraro2026realtime} which must reconstruct frames as fast as they are acquired,\cite{nayak2022realtime,blumenthal2024nlinv} therefore gain little computationally from shorter frames, and dividing a fixed acquisition into more frames increases the total reconstruction cost even though the amount of acquired data is unchanged. This cost is compounded as few-spoke frames are typically reconstructed with iterative or learned methods that apply the encoding operator many times for data consistency.\cite{block2007radialtv,hammernik2018varnet,aggarwal2019modl} Unrolled networks additionally differentiate through it during training,\cite{hammernik2018varnet,aggarwal2019modl,ramzi2022ncpdnet} and the resulting computational cost\cite{kofler2021iterative,iakovlev2025imunne} has motivated networks that remove explicit $k$-space data consistency altogether.\cite{waddington2023automap,murray2024movienet}

Conventionally applied radial encoding operators either retain this fixed per-frame cost or gain speed through approximation. The standard approach, the nonuniform fast Fourier transform (NUFFT), interpolates between the acquired samples and a finer Cartesian grid and applies a two-dimensional FFT,\cite{jackson1991gridding,fessler2003nufft,barnett2019finufft} and is widely available on GPUs.\cite{knoll2014gpunufft,muckley2020torchkbnufft,shih2021cufinufft,smith2019tron} Fewer spokes reduce the interpolation work, but not the FFT. When the forward and adjoint operators are applied together, as in iterative solvers, Toeplitz methods combine them into a single FFT-based convolution, removing the interpolation from each iteration, but their cost still does not decrease with spoke count.\cite{wajer2001toeplitz,fessler2005toeplitz,baron2018rapid} Alternatively, GRAPPA operator gridding (GROG) shifts each acquired sample to its nearest Cartesian location before reconstruction, using weights calibrated from the multicoil data, so that each iteration needs only a Cartesian FFT.\cite{seiberlich2007grog,saybasili2010rtgrog} The solver then fits these estimated Cartesian samples rather than the acquired data, trading accuracy for speed.

Projection-domain encoding offers an alternative radial reconstruction approach with computational cost proportional to the number of acquired spokes but is rarely used in MRI. By the Fourier slice theorem, each radial readout is the one-dimensional Fourier transform of a projection of the image, so a spoke can be encoded by projecting (splatting) the image onto a line along the spoke direction and applying a one-dimensional FFT. Related footprint methods are established in volume rendering and X-ray tomography,\cite{westover1990footprint,lewitt1990kb,deman2004distance} and early radial MRI studies used projection--backprojection for sensitivity encoding (SENSE) and sparse reconstruction.\cite{qu2007radialsense,ye2007focuss} Of these, Qu et al.\ found that projection--backprojection took less time per iteration than gridding in a 16-spoke phantom simulation and more time in a 32-spoke in vivo example at higher spatial resolution.\cite{qu2007radialsense} At the time, such low spoke counts were of limited practical use, and NUFFT-based encoding became standard. More recently, Catal\'an et al.\ reconstructed cardiac cine from retrospectively undersampled data with four or eight spokes per frame, using the Fourier slice theorem to encode a continuous neural field.\cite{catalan2025neuralfields} Such few-spoke regimes, now reached by compressed-sensing and learned reconstruction, are where projection-domain encoding should be most advantageous. However, to our knowledge, neither the spoke count below which it outperforms modern GPU NUFFT and Toeplitz operators nor the dependence of this crossover on matrix size has been characterised.

Here we introduce KPSplat ($k$-space encoding by projection splatting), an optimised open-source GPU implementation of projection-domain encoding for two-dimensional and stack-of-stars radial acquisitions, with differentiable forward, adjoint, and normal operators. KPSplat spreads each coil-weighted pixel onto an oversampled projection with a compact kernel and corrects for that kernel after the one-dimensional FFT, as in a NUFFT, so accuracy is set by the kernel width and oversampling. We derive how the crossover spoke count scales with matrix size, verify accuracy against a nonuniform discrete Fourier transform (NUDFT), and benchmark splatting against GPU NUFFT and Toeplitz operators. We also measure end-to-end timings for spatial total variation (TV) phantom reconstruction with GROG as an additional comparator, golden-angle radial sparse parallel (GRASP) liver reconstruction across frame rates, and unrolled network training and inference with model-based deep learning (MoDL).

\begin{figure*}[t]
\centering
\includegraphics[width=\textwidth]{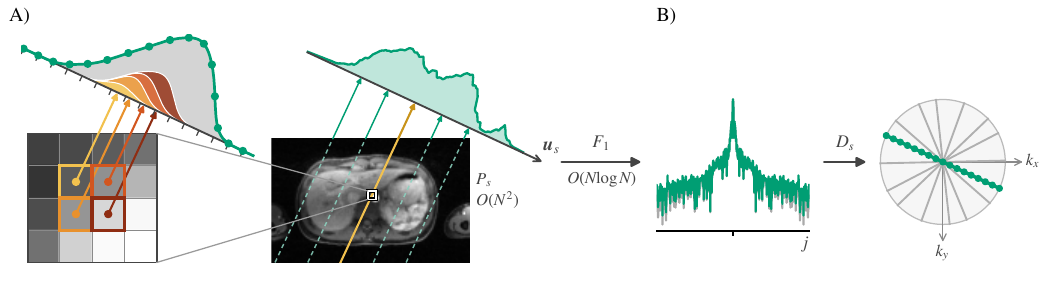}
\caption{Projection-domain encoding of one spoke. A) Splatting. Each pixel of the coil-weighted, phase-shifted image $z_{c,s}$ adds the kernel $\varphi$, scaled by its value, to the bins of the projection grid nearest its projected position. Left: a $4\times4$-pixel region (boxed in the image), with the kernels of four pixels coloured, the contribution of the other 12 pixels in grey, and their sum in green. Right: the splat $P_sz_{c,s}$ of the whole image onto the projection grid, which lies along the spoke direction $\boldsymbol u_s$. B) The magnitude of the one-dimensional FFT $F_1$ of the splat against frequency index $j$ on a logarithmic scale, before (grey) and after (green) deapodisation, and the encoded spoke returned by $D_s$ among the golden-angle spokes of one frame in the $k_x$--$k_y$ plane. Annotations give the cost of each stage per spoke. The example uses the magnitude of the 21-spoke liver frame of Figure~\ref{fig:grasp}A, cropped vertically, with a $256\times256$ matrix, 512 samples per spoke, twofold grid oversampling, and a kernel width of seven bins.}
\label{fig:schematic}
\end{figure*}

\section{Theory}\label{sec:theory}

We consider encoding each radial spoke in three steps: projecting the coil-weighted image onto a line along the spoke direction, Fourier transforming this one-dimensional projection, and correcting for the smoothing introduced by the projection kernel.

\subsection{Projection-domain encoding}
For an $N\times N$ image $x$ and coil sensitivity $C_c$, sample $j$ of spoke $s$ is given, up to a common normalisation, by
\begin{equation}
 (A_cx)_{s,j}=\sum_{\boldsymbol r}
 C_c(\boldsymbol r)x(\boldsymbol r)
 e^{-\mathrm{i}\boldsymbol k_{s,j}\cdot\boldsymbol r},
 \label{eq:fourier}
\end{equation}
with centred integer pixel coordinates $\boldsymbol r$ and spatial frequency $\boldsymbol k_{s,j}$. A uniformly sampled spoke of $K$ readout samples has $\boldsymbol k_{s,j}=\boldsymbol k_{s,0}+j\Delta k\,\boldsymbol u_s$ for $j=-K/2,\dots,K/2-1$, with unit direction $\boldsymbol u_s$ and spacing $\Delta k$ in radians per pixel. The offset $\boldsymbol k_{s,0}$ is the $k$-space position of sample $j=0$, which is zero unless the spoke is shifted off centre. Absorbing this offset into $z_{c,s}(\boldsymbol r)=C_c(\boldsymbol r)x(\boldsymbol r)e^{-\mathrm{i}\boldsymbol k_{s,0}\cdot\boldsymbol r}$ leaves
\begin{equation}
 (A_cx)_{s,j}=\sum_{\boldsymbol r}z_{c,s}(\boldsymbol r)\,
 e^{-\mathrm{i}j\Delta k\,\boldsymbol u_s\cdot\boldsymbol r}.
 \label{eq:slice}
\end{equation}
This is the discrete form of the slice theorem, in which the frequencies $j$ are integers and the projected positions $\boldsymbol u_s\cdot\boldsymbol r$ are nonuniform, so that each spoke is a one-dimensional type-1 NUFFT with $N^2$ sources. We evaluate it on a uniform one-dimensional projection grid of $M=\sigma K$ bins along $\boldsymbol u_s$, with oversampling factor $\sigma$. The simplest projection assigns each pixel to its nearest grid bin. However, this displaces each pixel by up to half a bin, introducing a pixel-dependent phase error of up to $\pi/4$ at the edge of the retained band with twofold oversampling, which cannot be corrected afterwards. We instead spread (splat) every pixel over a kernel width of $w$ bins with a smooth compact kernel $\varphi$,
\begin{equation}
 (P_s z_{c,s})_m=\sum_{\boldsymbol r}z_{c,s}(\boldsymbol r)\,
 \varphi\!\left(m-\tfrac M2-\tfrac{M\Delta k}{2\pi}\boldsymbol u_s\cdot\boldsymbol r\right),
 \label{eq:splat}
\end{equation}
where $m=0,\dots,M-1$ indexes the grid bins. Apart from a small aliasing error, this preserves each pixel's position up to a pixel-independent factor, the kernel transform, so a one-dimensional FFT $F_1$ and division by this factor (deapodisation) at the retained frequencies complete the forward operator,
\begin{equation}
 \widetilde A_{c,s}x=D_sF_1P_sz_{c,s},
 \label{eq:factorization}
\end{equation}
where $D_s$ combines deapodisation, sample selection, and normalisation (Figure~\ref{fig:schematic}). Stacking the outputs over coils and spokes gives the splatting approximation $\widetilde A$. The adjoint is correspondingly a backprojection, in which each spoke is deapodised, inverse Fourier transformed, and interpolated from the projection grid onto the image pixels (a one-dimensional type-2 NUFFT) before coil combination.

Equation~\ref{eq:slice} requires uniform sampling along each spoke, and a sample displaced by $\delta\boldsymbol k$ from this model incurs a phase error of up to $|\delta\boldsymbol k|R$ at image radius $R$. A shift of a whole spoke, such as a gradient delay,\cite{block2011delay,rosenzweig2019ring} is instead represented exactly by $\boldsymbol k_{s,0}$.

\subsection{Computational cost}

Iterative reconstruction is typically dominated by repeated applications of the normal operator $\widetilde A^H\widetilde A$. For $S$ spokes per frame, the leading costs per coil of one application scale as
\begin{equation}
\begin{aligned}
 T_{\mathrm{splat}}&=\mathcal O(SN^2),\\
 T_{\mathrm{Toep}}&=\mathcal O(N^2\log N).
\end{aligned}
 \label{eq:cost}
\end{equation}
Splatting is dominated by spreading and gathering along each spoke, with a smaller contribution of $\mathcal O(SN\log N)$ from the one-dimensional FFTs, whose length $M$ is proportional to $N$. Toeplitz convolution requires two two-dimensional FFTs on a doubled grid. A direct NUFFT normal applies a forward and an adjoint NUFFT, each with one FFT on the oversampled grid and one $\mathcal O(SN)$ pass over the acquired samples (interpolation and gridding, respectively), so it also scales as $T_{\mathrm{Toep}}$. Equating the leading costs gives a crossover in spokes per frame of
\begin{equation}
 S^*\propto\log N,
 \label{eq:crossover}
\end{equation}
with an implementation- and hardware-dependent constant. Coil count and batch dimensions such as slices multiply both costs equally, so, to leading order, the crossover is independent of both and depends only logarithmically on matrix size. For a fixed acquisition divided into more frames, total splatting cost stays roughly constant as each spoke is processed once, whereas Toeplitz and NUFFT FFTs repeat per frame, favouring splatting at higher temporal resolution.

\section{Methods}\label{sec:methods}

\subsection{Implementation}
We implement the forward operator, its matched adjoint, and the normal operator $\widetilde A^HW\widetilde A$ with real nonnegative sample weights $W$ in PyTorch and Triton. Forward splatting uses a precomputed list of pixels grouped by grid bin, whereas the matched adjoint gathers grid bins directly, and both are deterministic. The list stores 16-bit pixel indices for images of up to $256^2$ pixels and 32-bit indices for larger images, at 6 and 8 bytes per pixel and spoke. A custom autograd function reapplies the self-adjoint normal during backpropagation, giving exact gradients for unrolled conjugate-gradient (CG) steps.

We use a polynomial kernel fitted to minimise relative Fourier-response error over fractional pixel positions and retained frequencies,
\begin{equation}
 \varphi(t)=\sum_{n=1}^{11}a_n\left[\max\!\left(0,1-(2t/w)^2\right)\right]^n,
 \label{eq:kernel}
\end{equation}
where $t$ is the offset in grid bins, with kernel width $w=7$, $\sigma=2$, and coefficients $a_n$ in the released code. This kernel matched an exponential-of-semicircle kernel in speed and accuracy and was faster than Kaiser--Bessel (Table~\ref{tab:detector_windows}). For stack-of-stars data, we apply an inverse Fourier transform along the Cartesian through-plane direction before reconstructing each slice.

\begin{figure*}[t]
\centering
\includegraphics[width=\textwidth]{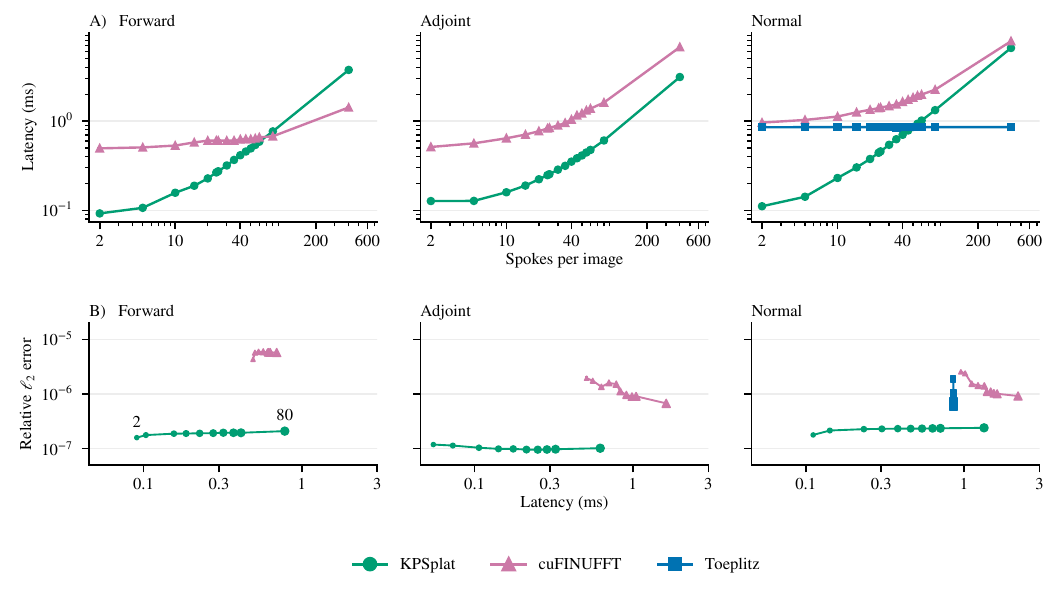}
\caption{Operator runtime and accuracy for $256\times256$ images with 16 coils on an RTX A6000. A) Runtime for one image against spokes per frame, as medians and interquartile ranges of 20 warm runs. Forward splatting crossed cuFINUFFT at approximately 69 spokes, adjoint splatting was faster at every sampled count, and the normal operator crossed Toeplitz at approximately 50 spokes. B) Relative $\ell_2$ error against an explicit double-precision NUDFT, plotted against runtime for one Shepp--Logan image. Each line connects 2--80 spokes per frame, with marker size increasing with spoke count. KPSplat used the polynomial kernel with $w=7$, and cuFINUFFT and Toeplitz used twofold oversampling at a requested tolerance of $10^{-6}$. Supporting Information Table~\ref{tab:operator_tradeoff} lists other kernel and plan settings.}
\label{fig:operator}
\end{figure*}

\subsection{Operator benchmarks}
To locate the crossover (Eq.~\ref{eq:crossover}), we measured single-precision forward, adjoint, and normal runtime for one image at $128^2$, $256^2$, and $384^2$ pixels ($K=2N$) with 16 coils over a range of spokes per frame, as medians of 20 warm runs with prepared operators on an RTX A6000 (Figure~\ref{fig:operator}), repeating the $256^2$-pixel normal-operator comparison on a Quadro RTX 8000 and an H200 (Table~\ref{tab:gpu_crossover}). Comparators were cuFINUFFT (reused plans, $10^{-6}$ tolerance, twofold oversampling),\cite{shih2021cufinufft} a batched Toeplitz normal, Torch KBNUFFT (Table~\ref{tab:operator_tradeoff}),\cite{muckley2020torchkbnufft} and the masked Cartesian GROG normal. Crossovers were linearly interpolated between adjacent spoke counts. We measured relative $\ell_2$ error against a double-precision NUDFT at $256^2$ pixels (Figure~\ref{fig:operator}B) and across kernel and plan settings for 16-image batches at 13 spokes (Table~\ref{tab:operator_tradeoff}).

\begin{figure*}[t]
\centering
\includegraphics[width=\textwidth]{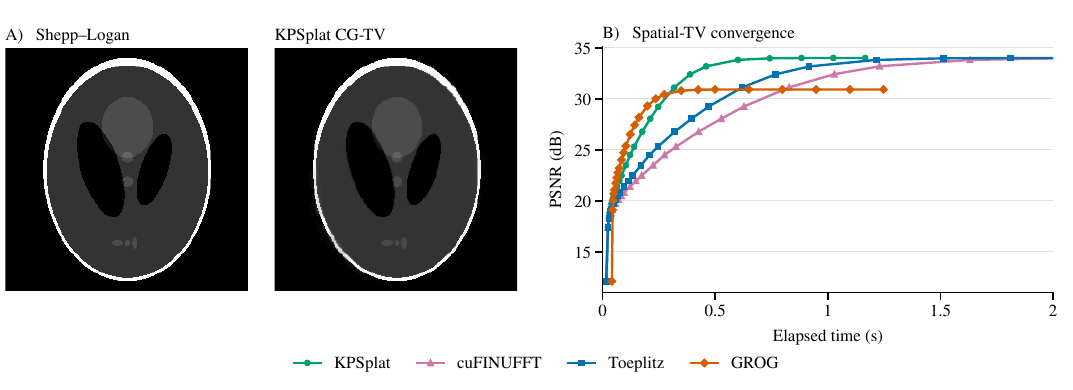}
\caption{Spatial-TV reconstruction of a single frame with 16 coils and 13 spokes. A) The reference Shepp--Logan phantom and the KPSplat CG-TV reconstruction ($w=7$) of frame 9 after 512 outer iterations, on the same 0--1 display scale. B) Magnitude peak signal-to-noise ratio (PSNR) of frame 9 against elapsed wall time for its reconstruction alone, including operator and right-hand-side preparation (and the eight-frame calibration and pregridding for GROG), with markers at the medians of nine warm runs at common outer-iteration checkpoints.}
\label{fig:cgtv}
\end{figure*}

\subsection{Reconstruction experiments}

\subsubsection{Spatial-TV phantom reconstruction}
We simulated 16 frames of a static $256^2$-pixel modified Shepp--Logan phantom (16 smooth coils, 13 golden-angle spokes per frame, 512 noiseless samples per spoke via double-precision cuFINUFFT) and reconstructed frame 9 alone with isotropic spatial TV,\cite{block2007radialtv}
\begin{equation}
 \widehat x=\arg\min_x\tfrac12\|W^{1/2}(Ax-y)\|_2^2+
 \alpha\sum_{\boldsymbol r}\|\nabla x(\boldsymbol r)\|_2,
 \label{eq:cgtv}
\end{equation}
where $A$ is the forward operator of each method, $\alpha$ the TV weight, and $\nabla x(\boldsymbol r)$ the in-plane finite-difference gradient. Splatting, direct cuFINUFFT, and Toeplitz shared the radial samples $y$ and ramp density weights $W$, whereas for GROG\cite{seiberlich2007grog} $y$ held the pregridded Cartesian data from the best of six variants (Table~\ref{tab:grog}), calibrated on frames 1--8, which the other methods did not use. All four used the same TV weight and split Bregman solver with CG updates (CG-TV).\cite{goldstein2009split} We tracked magnitude peak signal-to-noise ratio (PSNR) against total wall time (Figure~\ref{fig:cgtv}B).

\begin{figure*}[t]
\centering
\includegraphics[width=\textwidth]{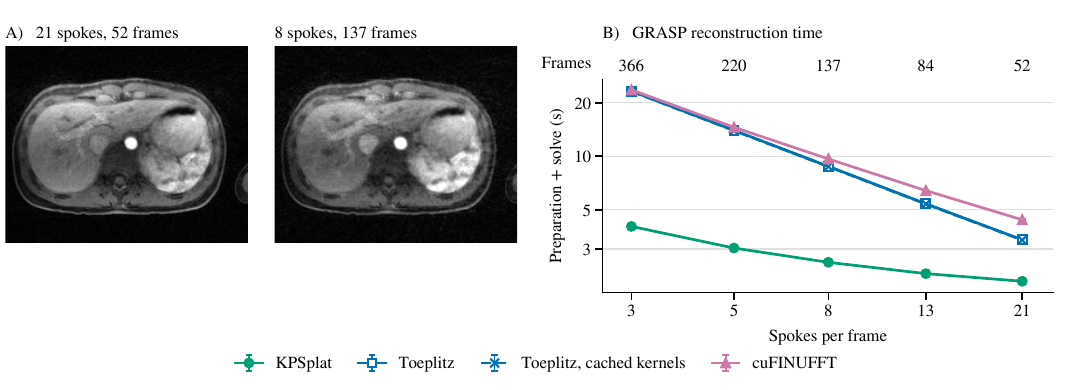}
\caption{Liver dynamic contrast-enhanced (DCE) GRASP at increasing frame rates from one 1100-spoke acquisition. A) The frame containing spoke 240 when consecutive spokes were grouped into 52 frames of 21 spokes and 137 frames of 8 spokes (KPSplat with $w=7$, common intensity scale). Across all groupings, relative complex-image differences from double-precision Toeplitz references were at most 0.047\% overall and 0.120\% in any frame. B) Preparation plus solve time for the single-slice $256^2$-pixel reconstruction of all complete frames with 18 updates on an RTX A6000, with frame counts above the panel. Points show medians of six warm runs and bars their range. Fresh and cached Toeplitz curves overlap.}
\label{fig:grasp}
\end{figure*}

\subsubsection{DCE GRASP}

We reconstructed one slice ($256^2$ pixels) of the 1100-spoke, 20-coil dynamic contrast-enhanced (DCE) liver dataset (512 samples per spoke) from the NYU CAI$^2$R XD-GRASP package\cite{feng2014grasp,feng2016xdgrasp} using temporal TV and 18 nonlinear CG updates. Consecutive spokes were grouped into complete frames of 3, 5, 8, 13, or 21 spokes (52--366 frames). Splatting, direct cuFINUFFT, and Toeplitz (fresh or cached kernels) were compared in single precision, timing preparation plus solve across six warm runs (Figure~\ref{fig:grasp}B) and recording peak GPU memory.

\begin{figure*}[t]
\centering
\includegraphics[width=\textwidth]{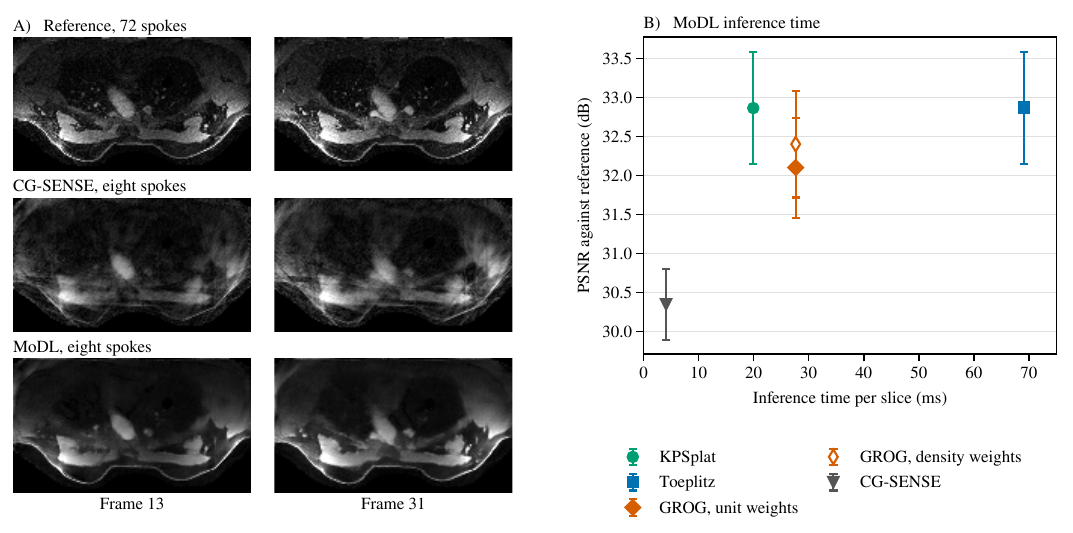}
\caption{Breast DCE reconstruction from eight spokes per frame. A) One slice of a held-out fastMRI examination at two of the four released time points, on the same crop and intensity scale, showing the released magnitude references, each reconstructed with temporal TV from 72 spokes, and CG-SENSE and eight-cascade residual U-Net MoDL with splatting data consistency for the central eight-spoke frame of each reference window. B) Magnitude PSNR relative to the references (peak set to each reference maximum, mean and standard deviation over 10 test examinations) versus single-precision inference time per slice on an RTX A6000 for 15,000-update MoDL models and CG-SENSE. GROG calibration was performed offline and is excluded from the timings.}
\label{fig:modl}
\end{figure*}

\subsubsection{Unrolled reconstruction of breast DCE data}

We trained a MoDL network\cite{aggarwal2019modl} on 50 breast DCE examinations (35 training, 5 validation, 10 test) obtained from the NYU fastMRI Initiative database (\url{https://fastmri.med.nyu.edu}).\cite{solomon2025fastmribreast,knoll2020fastmri,zbontar2018fastmri} NYU fastMRI investigators provided data but did not participate in analysis or writing of this report. In each examination, the 288 spokes of the second segment were grouped into 36 nonoverlapping eight-spoke frames and reconstructed at $320^2$ pixels with 16 coils and ESPIRiT coil-sensitivity maps estimated from all 288 spokes.\cite{uecker2014espirit} Nine successive frames shared one released 72-spoke temporal-TV magnitude target. Both in vivo datasets are public and de-identified, and no new human data were acquired.

After initialisation by the weighted adjoint $A^HWy$ of the measured data $y$ (ramp weights $W$ for radial data), each of the eight cascades $k$ employs its own lightweight two-dimensional residual U-Net (MONAI SegResNet)\cite{myronenko2019segresnet} to produce a denoised image $z_k$ from the current estimate, followed by five CG steps towards $(A^HWA+\lambda_k I)x=A^HWy+\lambda_k z_k$ with learned positive $\lambda_k$. Networks were trained with splatting, Toeplitz, and unit- or density-weighted GROG data consistency for 15,000 updates. GROG used the variant selected on the phantom (Table~\ref{tab:grog}), calibrated offline for each slice from the first 104 spokes of the segment, with occupied cells weighted equally or by their summed ramp weights. Validation-selected models and eight-spoke CG-SENSE\cite{pruessmann2001sense} were evaluated on the test examinations by magnitude PSNR, normalised root-mean-square error (NRMSE), and structural similarity (SSIM).

On an RTX A6000, we timed single-precision training updates and their CG blocks (splatting versus Toeplitz) and inference on eight-slice batches for all operators and 15-iteration splatting CG-SENSE.

\section{Results}\label{sec:results}

\subsection{Operator accuracy and crossover}

Splatting was the fastest radial normal operator below 44--50 spokes per frame, depending on matrix size, and had lower error than every cuFINUFFT setting tested (Figure~\ref{fig:operator}). For one image, interpolated crossovers were 44, 50, and 44 spokes at $128^2$, $256^2$, and $384^2$ pixels, consistent with the weak dependence on matrix size in Eq.~\ref{eq:crossover}, albeit with the drop at $384^2$ pixels reflecting the wider pixel indices needed above $256^2$ pixels. At $256^2$ pixels and five spokes, splatting, Toeplitz, and cuFINUFFT normals took 0.14, 0.85, and 1.03~ms. Forward splatting crossed cuFINUFFT near 69 spokes, and adjoint splatting was faster at every sampled count (Figure~\ref{fig:operator}A). Across GPUs at $256^2$ pixels, the single-image normal crossover fell from 50 spokes on the RTX A6000 to 31 on a Quadro RTX 8000 and 12 on an H200 (16 for 16 images, Table~\ref{tab:gpu_crossover}).

Against the NUDFT, splatting with $w=7$ had relative errors below $5\times10^{-7}$ in all three operations, near the single-precision floor, with no further gain at $w=8$ (Figure~\ref{fig:operator}B and Table~\ref{tab:operator_tradeoff}). The Toeplitz error in Figure~\ref{fig:operator}B reflects the $10^{-6}$ tolerance of its precomputed kernel, which could be tightened without changing its per-application runtime. Even at 1.25-fold oversampling and $10^{-2}$ tolerance, cuFINUFFT remained slower than splatting at 13 spokes while incurring errors above $10^{-3}$ (Table~\ref{tab:operator_tradeoff}). The prepared GROG normal took 0.28~ms at every spoke count and was faster than splatting from about 14 spokes, although it applies a Cartesian model in place of the radial operator.

\subsection{Reconstruction experiments}

\subsubsection{Spatial-TV phantom reconstruction}

For a single frame, splatting reached 32~dB in 0.37~s, against 0.72~s for Toeplitz and 0.96~s for direct cuFINUFFT (Figure~\ref{fig:cgtv}). The three radial operators converged to the same 34.0~dB after 512 outer iterations. GROG was the first method to reach 30~dB, at 0.24~s against 0.27~s for splatting, but finished at 30.9~dB.

\subsubsection{DCE GRASP}

Splatting shortened the liver GRASP reconstruction most at the fewest spokes per frame, and its time rose least when the acquisition was regrouped into more frames (Figure~\ref{fig:grasp}). Regrouping from 21 to 3 spokes per frame (52 to 366 frames) increased runtime from 1.98 to 4.02~s with splatting (2.0-fold), from 3.37 to 23.19~s with cached Toeplitz (6.9-fold), and from 4.39 to 23.65~s with direct cuFINUFFT (Figure~\ref{fig:grasp}B). At 13 and 8 spokes per frame, splatting took 2.18 and 2.53~s versus 5.38 and 8.74~s for cached Toeplitz. At 366 frames, peak process memory was 7.61~GiB with splatting, 10.36~GiB with cached Toeplitz, and 6.14~GiB with direct cuFINUFFT (Table~\ref{tab:gpu_memory}).

\subsubsection{Unrolled reconstruction of breast DCE data}

Eight-spoke MoDL agreed more closely with the references than CG-SENSE, and splatting more than halved the time of a training update and of inference relative to Toeplitz at the same accuracy (Figure~\ref{fig:modl}). Across 10 test examinations, mean PSNR was 32.9~dB for splatting and Toeplitz MoDL, 32.4 and 32.1~dB for density- and unit-weighted GROG, and 30.3~dB for CG-SENSE. Corresponding NRMSE was 27.4\%, 27.4\%, 29.0\%, 30.0\%, and 36.7\%, and SSIM was 0.879, 0.880, 0.870, 0.862, and 0.835. Inference took 20~ms per slice with splatting, 28~ms with GROG, and 69~ms with Toeplitz, versus 4.1~ms for CG-SENSE (Figure~\ref{fig:modl}B).

A training update for eight slices took 391~ms with splatting and 1185~ms with Toeplitz. Across all eight cascades, the CG blocks accounted for 221 and 1028~ms, respectively, including backpropagation.

\section{Discussion}\label{sec:discussion}

As predicted by the complexity analysis, the measured crossovers vary little across a ninefold range of pixel counts. The crossover is hardware-dependent, falling on an H200 as Toeplitz sped up more strongly than splatting, though batched reconstructions such as eight-spoke MoDL still lie below its 16-image crossover of 16 spokes. Per-operator gains carried through to spatial-TV convergence.

At fixed acquisition length, subdividing into more frames had far less impact on splatting runtime than on Toeplitz or NUFFT runtime, as its total operator cost is independent of frame count (Eq.~\ref{eq:cost}), leaving mainly frame-wise temporal-TV overhead. Similarly, splatting pixel lists stayed nearly constant across groupings while Toeplitz spectra grew sevenfold (Table~\ref{tab:gpu_memory}). We did not assess how far spoke counts can be reduced before image quality degrades, though learned reconstructions that make very short frames usable\cite{blumenthal2024nlinv} would benefit most.

GROG was the most competitive iterative comparator. Its Cartesian approximation yielded the fastest early convergence on the phantom, but retaining the exact radial measurements in NUFFT and projection-domain splatting achieved higher final accuracy, and in eight-spoke MoDL splatting was both faster and more accurate. Future work could compare learned gridding methods such as multisample GROG kernels.\cite{abraham2023igrog}

The MoDL experiment illustrates that splatting preserves full radial data-consistency accuracy while substantially accelerating both training and inference. At 20~ms per slice on an RTX A6000, a 48-slice $320^2$-pixel stack-of-stars would take approximately 1.0~s, and a smaller matrix or fewer spokes would reduce this further. Interactive real-time imaging, which operates well below the crossover, is therefore a natural second setting for these gains.

As limitations, the method accelerates encoding only below the spoke-count crossover and requires uniformly sampled radial readouts, although it could be extended to parallel-line trajectories.

\section{Conclusions}\label{sec:conclusions}

Projection-domain splatting enables radial encoding operators with cost proportional to the number of acquired spokes. As learned reconstructions make greater undersampling practical, more applications may operate in few-spoke regimes, where projection-domain splatting can reduce the cost of repeated data consistency.

\backsection*{Acknowledgements and funding}
This research was funded by the Cancer Council NSW Research Project Grant RG 25-01. D. E. J. Waddington received support from the Australian Government National Health and Medical Research Council Investigator Grant 2017140. J. Grover and D. E. J. Waddington acknowledge funding from Tour de Cure. M. Ferraro is supported by an Australian Government Research Training Program scholarship and a supplementary scholarship funded by Cancer Institute NSW grant TPG2175.

\backsection*{Conflicts of interest}
The authors declare no conflicts of interest.

\backsection*{Data and code availability}
The KPSplat operators and reconstruction code will be made available. The liver DCE sample dataset is publicly available from NYU CAI$^2$R (\url{https://cai2r.net/resources/xd-grasp-matlab-code/})\cite{feng2016xdgrasp} and the fastMRI breast dataset from its publishers.\cite{solomon2025fastmribreast}

\clearpage
\onecolumn
\setcounter{table}{0}
\renewcommand{\thetable}{S\arabic{table}}
\renewcommand{\theHtable}{S\arabic{table}}
\makeatletter\setlength\@fptop{\z@}\setlength\@fpsep{30\p@}\makeatother

\section*{Supporting information}

\begin{table}[!htbp]
\centering\small
\caption{Speed--accuracy trade-off of the forward and adjoint operators. Relative $\ell_2$ error against the double-precision NUDFT and median runtime over 20 warm runs are listed for cuFINUFFT, Torch KBNUFFT, and KPSplat, for a single-precision batch of 16 images of $256^2$ pixels with 16 coils and 13 golden-angle spokes of 512 samples on an RTX A6000.}
\label{tab:operator_tradeoff}\label{tab:detector_windows}
\begin{tabular*}{\textwidth}{@{\extracolsep{\fill}}llrrrr@{}}
\hline
 & & \multicolumn{2}{c}{Forward} & \multicolumn{2}{c}{Adjoint} \\
\cline{3-4}\cline{5-6}
Method & Setting & Relative error & Runtime (ms) & Relative error & Runtime (ms) \\
\hline
cuFINUFFT & tolerance $10^{-2}$, 2$\times$ oversampling & $3.8\times10^{-3}$ & 7.60 & $2.6\times10^{-3}$ & 7.52 \\
 & tolerance $10^{-3}$, 2$\times$ oversampling & $4.9\times10^{-4}$ & 7.62 & $3.6\times10^{-4}$ & 7.99 \\
 & tolerance $10^{-4}$, 2$\times$ oversampling & $3.6\times10^{-5}$ & 7.97 & $1.8\times10^{-5}$ & 8.58 \\
 & tolerance $10^{-5}$, 2$\times$ oversampling & $7.5\times10^{-6}$ & 8.04 & $3.1\times10^{-6}$ & 9.24 \\
 & tolerance $10^{-6}$, 2$\times$ oversampling\textsuperscript{$\dagger$} & $5.9\times10^{-6}$ & 8.50 & $1.2\times10^{-6}$ & 10.07 \\
 & tolerance $10^{-2}$, 1.25$\times$ oversampling & $1.9\times10^{-3}$ & 4.55 & $2.7\times10^{-3}$ & 5.15 \\
 & tolerance $10^{-4}$, 1.25$\times$ oversampling & $2.6\times10^{-5}$ & 5.20 & $2.2\times10^{-5}$ & 7.37 \\
 & tolerance $10^{-6}$, 1.25$\times$ oversampling & $1.2\times10^{-5}$ & 5.60 & $1.2\times10^{-5}$ & 10.73 \\
\hline
Torch KBNUFFT & $J=3$, 2$\times$ grid, sparse matrices & $2.9\times10^{-3}$ & 27.11 & $1.4\times10^{-3}$ & 57.40 \\
 & $J=4$, 2$\times$ grid, sparse matrices & $3.8\times10^{-4}$ & 29.30 & $3.3\times10^{-4}$ & 58.55 \\
 & $J=5$, 2$\times$ grid, sparse matrices & $2.9\times10^{-5}$ & 30.46 & $1.9\times10^{-5}$ & 60.05 \\
 & $J=6$, 2$\times$ grid, sparse matrices\textsuperscript{$\dagger$} & $3.3\times10^{-6}$ & 33.64 & $3.9\times10^{-6}$ & 64.85 \\
 & $J=8$, 2$\times$ grid, sparse matrices & $6.7\times10^{-7}$ & 50.05 & $1.8\times10^{-7}$ & 81.91 \\
 & $J=4$, 1.5$\times$ grid, sparse matrices & $2.5\times10^{-3}$ & 25.39 & $1.8\times10^{-3}$ & 42.56 \\
 & $J=6$, 1.5$\times$ grid, sparse matrices & $1.4\times10^{-4}$ & 31.11 & $1.5\times10^{-4}$ & 48.57 \\
 & $J=6$, 1.25$\times$ grid, sparse matrices & $1.8\times10^{-3}$ & 29.29 & $2.2\times10^{-3}$ & 40.46 \\
 & $J=6$, 2$\times$ grid, table interpolation & $5.6\times10^{-4}$ & 104 & $8.2\times10^{-5}$ & 179 \\
\hline
KPSplat & Exponential of semicircle (ES), $w=3$ & $5.9\times10^{-4}$ & 1.73 & $6.7\times10^{-4}$ & 1.59 \\
 & Exponential of semicircle (ES), $w=4$ & $4.9\times10^{-5}$ & 1.80 & $1.1\times10^{-4}$ & 1.58 \\
 & Exponential of semicircle (ES), $w=5$ & $4.2\times10^{-6}$ & 1.88 & $6.3\times10^{-6}$ & 1.58 \\
 & Exponential of semicircle (ES), $w=6$ & $5.3\times10^{-7}$ & 1.97 & $4.7\times10^{-7}$ & 1.58 \\
 & Exponential of semicircle (ES), $w=7$ & $2.1\times10^{-7}$ & 2.05 & $1.4\times10^{-7}$ & 1.58 \\
 & Exponential of semicircle (ES), $w=8$ & $2.4\times10^{-7}$ & 2.11 & $1.4\times10^{-7}$ & 1.81 \\
\cline{2-6}
 & Kaiser--Bessel (KB), $w=3$ & $4.4\times10^{-4}$ & 2.03 & $8.3\times10^{-4}$ & 1.71 \\
 & Kaiser--Bessel (KB), $w=4$ & $9.3\times10^{-5}$ & 2.14 & $1.0\times10^{-4}$ & 1.73 \\
 & Kaiser--Bessel (KB), $w=5$ & $5.4\times10^{-6}$ & 2.69 & $1.1\times10^{-5}$ & 2.16 \\
 & Kaiser--Bessel (KB), $w=6$ & $7.6\times10^{-7}$ & 2.82 & $5.7\times10^{-7}$ & 2.16 \\
 & Kaiser--Bessel (KB), $w=7$ & $2.2\times10^{-7}$ & 2.96 & $1.5\times10^{-7}$ & 2.16 \\
 & Kaiser--Bessel (KB), $w=8$ & $2.0\times10^{-7}$ & 3.11 & $1.2\times10^{-7}$ & 2.48 \\
\cline{2-6}
 & Fitted polynomial, $w=3$ & $3.6\times10^{-4}$ & 1.74 & $7.2\times10^{-4}$ & 1.60 \\
 & Fitted polynomial, $w=4$ & $5.2\times10^{-5}$ & 1.82 & $7.0\times10^{-5}$ & 1.60 \\
 & Fitted polynomial, $w=5$ & $5.6\times10^{-6}$ & 1.90 & $1.2\times10^{-5}$ & 1.60 \\
 & Fitted polynomial, $w=6$ & $4.5\times10^{-7}$ & 2.00 & $8.6\times10^{-7}$ & 1.61 \\
 & Fitted polynomial, $w=7$ & $2.1\times10^{-7}$ & 2.10 & $1.1\times10^{-7}$ & 1.61 \\
 & Fitted polynomial, $w=8$ & $2.3\times10^{-7}$ & 2.14 & $1.2\times10^{-7}$ & 1.85 \\
\cline{2-6}
 & \multicolumn{5}{l}{\textit{Default configuration}} \\
 & Fitted polynomial, $w=7$ \textsuperscript{$\dagger$} & $2.1\times10^{-7}$ & 2.10 & $1.1\times10^{-7}$ & 1.61 \\
\hline
\end{tabular*}
\par\smallskip
\parbox{\textwidth}{\footnotesize
$J$, neighbours per axis. $w$, kernel width in projection-grid bins. KPSplat rows used twofold projection-grid oversampling, kernel-specific deapodisation, and the analytic normalisation gain. The Kaiser--Bessel rows used shape parameters following Beatty et al.\cite{beatty2005oversampling} The default-configuration row differs only in that the data layout was selected automatically. $^\dagger$Standard setting of each method.}
\end{table}

\begin{table}[!htbp]
\centering\normalsize
\captionsetup{width=.8\textwidth}
\caption{Normal-operator runtime and crossover with Toeplitz on three GPUs. Median single-precision runtimes at five spokes and crossover spoke counts are listed at $256^2$ pixels with 16 coils, for one image and for a batch of 16.}
\label{tab:gpu_crossover}
\begin{tabular*}{.8\textwidth}{@{\extracolsep{\fill}}lrrrrr@{}}
\hline
 & & \multicolumn{2}{c}{Normal runtime at five spokes (ms)} & \multicolumn{2}{c}{Crossover (spokes)} \\
GPU & Images & KPSplat & Toeplitz & Interpolated & Between \\
\hline
RTX A6000 & 1 & 0.14 & 0.85 & 50.0 & 45 and 50 \\
RTX A6000 & 16 & 1.51 & 12.49 & 46.5 & 45 and 50 \\
Quadro RTX 8000 & 1 & 0.29 & 1.09 & 30.6 & 30 and 35 \\
Quadro RTX 8000 & 16 & 2.88 & 15.83 & 27.9 & 25 and 30 \\
H200 & 1 & 0.10 & 0.17 & 12.4 & 10 and 15 \\
H200 & 16 & 0.70 & 2.03 & 15.8 & 15 and 20 \\
\hline
\end{tabular*}
\par\smallskip
\parbox{.8\textwidth}{\small
Runtimes are medians of 20 warm applications of the default KPSplat operator ($w=7$). Crossovers were linearly interpolated between the two adjacent sampled spoke counts shown, from sweeps at 2, 5, 10, 15, 20, 24, 25, 30, 35, 40, and 80 spokes per frame, with 45, 50, 55, and 60 spokes also sampled on the RTX A6000. All GPUs ran PyTorch 2.9.1 (CUDA 12.8), Triton 3.5.1, and cuFINUFFT 2.5.1.}
\end{table}

\begin{table}[!htbp]
\centering\normalsize
\captionsetup{width=.75\textwidth}
\caption{Screening of GROG variants for the spatial-TV phantom reconstruction. Complex NRMSE (\%) is listed for the selection frames (1--8, which also supplied calibration) and the evaluation frames (9--16, unseen spoke orientations) of the 13-spoke, 16-coil $256^2$-pixel phantom.}
\label{tab:grog}
\begin{tabular*}{.75\textwidth}{@{\extracolsep{\fill}}lrr@{}}
\hline
Method & Selection (frames 1--8) & Evaluation (frames 9--16) \\ \hline
Cartesian GROG & 11.63 & 11.73 \\
Cartesian GROG, $4\times$ readout & 11.42 & 11.49 \\
Radial SC-GROG & 17.41 & 17.48 \\
RT-GROG & 18.17 & 18.28 \\
LieGROG & 34.78 & 35.16 \\
LieGROG, unitary & 45.27 & 45.17 \\
\hline\end{tabular*}
\par\smallskip
\parbox{.75\textwidth}{\small
Variants were Cartesian calibration without and with Fourier interpolation of the readout to fourfold oversampling, radial self-calibration (SC-GROG),\cite{seiberlich2008scgrog} its 0.1-cell lookup table (RT-GROG),\cite{saybasili2010rtgrog} and LieGROG without and with unitary projection.\cite{wech2026liegrog} All used the same spatial-TV weight and solver. The fourfold-readout variant had the lowest selection NRMSE and was used in Figure~\ref{fig:cgtv} with unit weight per occupied cell. Cartesian variants were calibrated on the central $32\times32$ $k$-space region of the gridded 104 spokes of frames 1--8, with one unit-shift operator per axis fitted by unregularised least squares. Samples sharing a cell were averaged or, in the density-weighted breast reconstructions, summed with their ramp weights.}
\end{table}

\begin{table}[!htbp]
\caption{GPU memory of the liver GRASP reconstructions. Peak process memory and stored-table size are listed for the $256^2$-pixel, 20-coil reconstructions at 52 and 366 frames on an RTX A6000.}
\label{tab:gpu_memory}
\centering\normalsize\setlength{\tabcolsep}{3pt}
\begin{tabular*}{\textwidth}{@{\extracolsep{\fill}}rrrrrrrr@{}}
\hline
 & & \multicolumn{4}{c}{Peak process GPU memory (GiB)} & \multicolumn{2}{c}{Stored tables (MiB)} \\
 & & & Direct & \multicolumn{2}{c}{Toeplitz} & & \\
Frames & Spokes & KPSplat & cuFINUFFT & Fresh & Cached & KPSplat & Toeplitz \\
\hline
52 & 21 & 2.35 & 1.29 & 6.33 & 6.27 & 479.0 & 104 \\
366 & 3 & 7.61 & 6.14 & 12.04 & 10.36 & 481.6 & 732 \\
\hline
\end{tabular*}
\par\medskip
\parbox{\textwidth}{\small
Peak memory is the maximum process reading in an isolated run, sampled via the NVIDIA Management Library every 5~ms. Stored tables are the splatting pixel lists or the Toeplitz kernel spectra, which were already resident for cached Toeplitz. cuFINUFFT plans count towards process memory only.}
\end{table}

\end{document}